\documentclass[a4paper]{article}
\pdfoutput=1

\usepackage[utf8]{inputenc}
\usepackage[type={CC},modifier={by},version={4.0},imagemodifier={-80x15},hyperxmp=false]{doclicense}

\usepackage{amsmath}
\usepackage{amsthm}
\newtheorem{definition}{Definition}
\newtheorem{proposition}{Proposition}

\usepackage[hyphens]{url}
\usepackage{xcolor}
\usepackage[numbers,sort]{natbib}
\usepackage{hyperref}

\usepackage[T1]{fontenc}
\usepackage{booktabs}
\usepackage{algorithm}
\usepackage{algpseudocode}
\makeatletter
\renewcommand\fs@ruled{\def\@fs@cfont{\bfseries}\let\@fs@capt\floatc@ruled
  \def\@fs@pre{\hrule height.8pt depth0pt \kern5pt}%
  \def\@fs@post{\kern2pt\hrule\relax}%
  \def\@fs@mid{\kern5pt\hrule\kern5pt}%
  \let\@fs@iftopcapt\iftrue}
\makeatother
\usepackage{caption}
\usepackage{fancyvrb}
\usepackage{enumitem}

\hypersetup{
    colorlinks=true,
    linkcolor=black,
    citecolor=blue,
    urlcolor=violet,
    pdftitle={PBKDF2 Inherits HMAC Key Collisions},
    pdfauthor={Milan Brož},
}

\title{PBKDF2 Inherits HMAC Key Collisions}

\author{
Milan Brož \\ \normalsize Cryptsetup project \\ \normalsize\href{mailto:gmazyland@gmail.com}{gmazyland@gmail.com}
}

\date{
\normalsize December 2026
}

\newcommand{\concat}{\mathbin{\|}}        
\newcommand{\xor}{\oplus}                  
\newcommand{\klen}{\textit{kLen}}
\newcommand{\ipad}{\mathrm{ipad}}
\newcommand{\opad}{\mathrm{opad}}
\newcommand{\defrow}[2]{\textbf{#1} & #2 \\}
\newcommand{\zeros}[1]{0^{#1}}            

\begin{document}
\maketitle
\vspace{-1.6\baselineskip}

\begin{abstract}
HMAC (Hash-based Message Authentication Code) has colliding keys, because a key shorter than the hash block size is padded with zero bytes and a longer key is replaced by its hash.
We call the resulting collisions zero-padding and long-key collisions.
Since PBKDF2 (Password-Based Key Derivation Function~2) uses HMAC keyed with the password in every iteration, it inherits both collision types, independently of the salt and the iteration count.
Neither RFC~8018 nor NIST SP~800-132 describes these collisions.
We describe the PBKDF2 collisions and demonstrate both collision types with OpenSSL.
The same collisions exist in scrypt, which uses PBKDF2 internally.
Applications that use PBKDF2 output to verify or identify binary input of variable length should mitigate these collisions.
\end{abstract}

\begin{center}
\doclicenseText
\end{center}

\section{Introduction}

Password-based key derivation functions (PBKDFs) derive a cryptographic key from a password or passphrase.
Such input is usually a low-entropy string of characters entered on a keyboard, but a PBKDF can also be applied to binary input.
One of the most widely deployed PBKDFs is PBKDF2, standardized in PKCS\#5~\cite{RFC8018} and NIST SP~800-132~\cite{NIST.SP.800-132}.

In practice, PBKDF2 is used with HMAC~\cite{RFC2104, fips198-1} as the pseudorandom function, keyed with the password.
Dodis et al.~\cite{DodisRST12} observe that distinct HMAC keys with the same pre-processed (padded) form, which they call colliding, produce the same HMAC output for every message.
Such keys arise in two ways.
A short key is padded with zero bytes, and a long key is replaced by its hash.
Dodis et al.\ also remark that colliding keys reduce the dictionary search space of PKCS\#5 if passwords can end with zero bytes~\cite[full version, Section~4.2]{DodisRST12}.
They consider a simplified PKCS\#5 with a single HMAC call and are not aware of any exploitable vulnerability in practice.
Outside the academic literature, long-key collisions in PBKDF2 have been documented~\cite{bynens-pbkdf2}, and the zero-padding collision was reported in the PHP bug tracker~\cite{php-bug-71918}.
To our knowledge, neither the standards nor the academic literature states the exact collisions for the full PBKDF2 function, demonstrates them, or reports an affected application.
Because of these collisions, distinct inputs with the same PBKDF2 output are easy to construct, so the output cannot serve as a unique identifier of its input.
This matters for applications that use PBKDF2 to verify binary input of variable length.
These collisions are not attacks on PBKDF2 as a password-hashing function.
To construct a colliding input, an attacker must already know the original input or, for a long input, its hash.
For guessing an unknown password, the collisions can only reduce the number of candidates to try.
The number of non-equivalent long candidates is bounded by the number of hash values~\cite{RFC8018}, and short candidates that differ only in trailing zero bytes need to be tried only once.

\paragraph{Standards.}
Neither RFC~8018~\cite{RFC8018} nor SP~800-132~\cite{NIST.SP.800-132} mentions colliding inputs, and neither limits the length or the content of the input.
RFC~8018 notes for HMAC-SHA-1 that a key longer than the block size is hashed first, but only to point out that this limits the effective search space of the derived key.
RFC~2104~\cite{RFC2104} and FIPS~198-1~\cite{fips198-1} define the HMAC key pre-processing that causes the collisions, but do not describe its effect on applications that use HMAC with keys of variable length.

\paragraph{Contribution.}
We state and prove the exact PBKDF2 collisions for both HMAC collision types, with length bounds given by the hash block size (Section~\ref*{sec:pbkdf2}).
We demonstrate the collisions with the OpenSSL command-line tool, using parameters that meet the SP~800-132 minimum values (Section~\ref*{sec:demo}).
We also show that scrypt~\cite{RFC7914}, which processes its input with PBKDF2, has the same collisions.
Solar Designer already showed a long-key collision in scrypt, and we add the zero-padding collision (Section~\ref*{sec:scrypt}).
Finally, we list mitigations and describe an affected application, the LUKS volume key digest (Section~\ref*{sec:conclusion}).

\section{HMAC and PBKDF2 definitions}

Throughout the paper, $\concat$ denotes concatenation of byte strings, $\xor$ denotes bitwise exclusive-or, $|X|$ is the length of $X$ in bytes and $\zeros{z}$ is a string of $z$ zero bytes.

\paragraph{HMAC.} The function $\mathrm{MAC} = \mathrm{HMAC}(K, m)$ is defined in~\cite{RFC2104, fips198-1} and shown in Algorithm~\ref*{alg:hmac}.

\begin{algorithm}[tb]
  \caption{HMAC}
  \label{alg:hmac}
  {\small
  \begin{tabular}{@{}ll@{}}
    \defrow{$\mathrm{HASH}$}{hash function}
    \defrow{$B$}{input block size of $\mathrm{HASH}$, in bytes}
    \defrow{$L$}{output (digest) size of $\mathrm{HASH}$, in bytes}
    \defrow{$K$}{secret key}
    \defrow{$K_0$}{the key $K$ pre-processed to a $B$-byte string}
    \defrow{$\ipad$}{inner pad: byte \texttt{0x36} repeated $B$ times}
    \defrow{$\opad$}{outer pad: byte \texttt{0x5c} repeated $B$ times}
    \defrow{$m$}{message to authenticate, a binary string}
  \end{tabular}}
  \par\smallskip\hrule\smallskip
  \begin{algorithmic}[1]
    \If{$|K| = B$}
      \State $K_0 \gets K$
    \ElsIf{$|K| > B$}
      \State $K_0 \gets \mathrm{HASH}(K) \concat \zeros{B-L}$
    \Else
      \State $K_0 \gets K \concat \zeros{B-|K|}$
    \EndIf
    \State \Return $\mathrm{MAC} \gets \mathrm{HASH}\!\big((K_0 \xor \opad) \concat \mathrm{HASH}\!\big((K_0 \xor \ipad) \concat m\big)\big)$
  \end{algorithmic}
\end{algorithm}

The HMAC output depends on the key $K$ only through $K_0$.
All hash functions considered here have $L \le B$.
Table~\ref*{tab:blocksize} lists $B$ and $L$ for common hash functions.
For SHA-3, $B$ is the sponge rate~\cite{fips202}.

\begin{table}[H]
  \centering
  \setlength{\belowcaptionskip}{8pt}
  \caption{Hash block size $B$ and digest size $L$ in bytes.}
  \label{tab:blocksize}
  \begin{tabular}{@{}lrr@{}}
    \toprule
    Hash & $B$ & $L$ \\
    \midrule
    SHA-1 & 64 & 20 \\
    SHA-224, SHA-256 & 64 & 28, 32 \\
    SHA-384, SHA-512 & 128 & 48, 64 \\
    SHA3-224 & 144 & 28 \\
    SHA3-256 & 136 & 32 \\
    SHA3-384 & 104 & 48 \\
    SHA3-512 & 72 & 64 \\
    \bottomrule
  \end{tabular}
\end{table}

\paragraph{PBKDF2.} The function $DK = \mathrm{PBKDF2}(P, S, C, \klen)$ is defined in~\cite{RFC8018, NIST.SP.800-132} and shown in Algorithm~\ref*{alg:pbkdf2}.
We call $P$ the input of PBKDF2; it can be a password or a binary key.

\vspace{-4pt}
\begin{algorithm}[H]
  \caption{PBKDF2}
  \label{alg:pbkdf2}
  {\small
  \begin{tabular}{@{}ll@{}}
    \defrow{$P$}{input (password or key), a binary string}
    \defrow{$S$}{salt, a binary string}
    \defrow{$C$}{iteration count, $C \ge 1$}
    \defrow{$\klen$}{output length in bytes, positive, at most $(2^{32}-1) \cdot L$}
    \defrow{$L$}{HMAC output length in bytes (digest size of $\mathrm{HASH}$)}
    \defrow{$\mathrm{INT32BE}(i)$}{32-bit big-endian encoding of the integer $i$}
    \defrow{$T_{\langle 0\dots r-1\rangle}$}{truncation of $T$ to its first $r$ bytes}
    \defrow{$DK$}{derived key (output)}
  \end{tabular}}
  \par\smallskip\hrule\smallskip
  \begin{algorithmic}[1]
    \State $\mathit{len} \gets \lceil \klen / L \rceil$
    \State $r \gets \klen - (\mathit{len} - 1)\cdot L$
    \For{$i \gets 1$ \textbf{to} $\mathit{len}$}
      \State $T_i \gets \zeros{L}$;\quad $U_0 \gets S \concat \mathrm{INT32BE}(i)$
      \For{$j \gets 1$ \textbf{to} $C$}
        \State $U_j \gets \mathrm{HMAC}(P, U_{j-1})$;\quad $T_i \gets T_i \xor U_j$
      \EndFor
    \EndFor
    \State \Return $DK \gets T_1 \concat \dots \concat (T_{\mathit{len}})_{\langle 0\dots r-1\rangle}$
  \end{algorithmic}
\end{algorithm}

\newpage
\section{HMAC colliding keys} \label{sec:hmac}

\begin{definition}[Colliding keys, adapted from~\cite{DodisRST12}]
Keys $K \neq K'$ collide in HMAC if $K_0 = K'_0$.
\end{definition}

\noindent Colliding keys give $\mathrm{HMAC}(K, m) = \mathrm{HMAC}(K', m)$ for every message $m$.
The key pre-processing in Algorithm~\ref*{alg:hmac} creates two types of colliding keys:

\begin{description}
  \item[Zero-padding collision.] $K$ and $K' = K \concat \zeros{z}$ with $1 \le z \le B - |K|$.\\
    Equivalently, a key $K$ with $|K| \le B$ that ends with zero bytes collides with the same key with one or more of these trailing zero bytes removed.
  \item[Long-key collision.] $K$ with $|K| > B$ and $K' = \mathrm{HASH}(K)$.
\end{description}

The two collision types can also be combined.
A key $K$ with $|K| > B$ collides with $\mathrm{HASH}(K) \concat \zeros{z}$ for $1 \le z \le B - L$, and also with $\mathrm{HASH}(K)$ with one or more of its trailing zero bytes removed, if it has any.
Distinct keys of the same length do not collide if the length is at most $B$.
Two distinct keys longer than $B$ bytes, of equal or different length, collide if and only if their hashes are equal.
For SHA-1, such key pairs are known~\cite{StevensBKAM17}.
Dodis et al.~\cite{DodisRST12} also define ambiguous key pairs, which do not produce equal HMAC output and are not discussed here.

The existence of colliding keys does not contradict the security proofs of HMAC~\cite{Bellare06, BellareCK96}, which assume a uniformly random key of a fixed length.

\section{PBKDF2 collisions} \label{sec:pbkdf2}

PBKDF2 calls HMAC with its input $P$ as the key in every iteration (Algorithm~\ref*{alg:pbkdf2}, line~6).
The key collisions of Section~\ref*{sec:hmac} therefore transfer to PBKDF2 directly.

\begin{proposition} \label{prop:pbkdf2}
Let PBKDF2 use HMAC with block size $B$ and digest size $L$, and let $P_0$ and $P'_0$ be the HMAC pre-processed keys of the inputs $P$ and $P'$.
If $P_0 = P'_0$, then
\[
  \mathrm{PBKDF2}(P, S, C, \klen) = \mathrm{PBKDF2}(P', S, C, \klen)
\]
for every salt $S$, iteration count $C$ and length $\klen$. This holds in particular for
\begin{enumerate}[leftmargin=2em]
  \item $P' = P \concat \zeros{z}$ with $1 \le z \le B - |P|$ (zero-padding collision),
  \item $P' = \mathrm{HASH}(P)$ with $|P| > B$ (long-key collision),
  \item $|P| > B$ and either $P' = \mathrm{HASH}(P) \concat \zeros{z}$ with $1 \le z \le B - L$, or $P'$ is $\mathrm{HASH}(P)$ with one or more of its trailing zero bytes removed (both combined).
\end{enumerate}
\end{proposition}

\begin{proof}
The HMAC output depends on the key only through its pre-processed form, so $\mathrm{HMAC}(P, m) = \mathrm{HMAC}(P', m)$ for every message $m$.
The value $U_0$ does not depend on $P$, so by induction on the iteration index $j$ every $U_j$ in Algorithm~\ref*{alg:pbkdf2} is the same for both inputs, and so is $DK$.
In the three cases, $P_0 = P'_0$ follows from lines 1--7 of Algorithm~\ref*{alg:hmac}, because $|\mathrm{HASH}(P)| = L \le B$.
\end{proof}

For SHA-256 ($B = 64$), an 8-byte input collides with the same input followed by 1 to 56 zero bytes (total length 9 to 64 bytes).
With 57 zero bytes (65 bytes in total), the input is longer than $B$ and is hashed, so the collision disappears.

The proposition holds for every hash function with $L \le B$, in particular for all functions in Table~\ref*{tab:blocksize}.
Up to the order of $P$ and $P'$, the three cases are the only pairs of distinct inputs with equal pre-processed keys, except pairs in which both inputs are longer than $B$ bytes, which have equal pre-processed keys if and only if their hashes are equal.

A function that calls PBKDF2 internally has the same collisions if it passes its own input to PBKDF2 as $P$ without any change and does not use this input anywhere else.
An example is scrypt, described in Section~\ref*{sec:scrypt}.

\section{Demonstration with OpenSSL} \label{sec:demo}

This section illustrates Proposition~\ref*{prop:pbkdf2} with the OpenSSL command \texttt{openssl kdf}~\cite{openssl-kdf}, for the two collision types.
Every command is complete and can be pasted into a shell; long arguments continue on the next line after a backslash.

All examples use a 16-byte salt, 1000 iterations and a 16-byte output.
The salt length, iteration count and output length satisfy the minimum values required or recommended by SP~800-132~\cite{NIST.SP.800-132}, and these minimum values do not prevent the collisions.

Figure~\ref*{fig:demo-zero} shows the 8-byte password \texttt{password} with appended zero bytes.
The \texttt{hexpass} option is required, because zero bytes cannot be passed as a text password.
The output is the same up to the total length $B = 64$ and changes with the first byte beyond it.

Figure~\ref*{fig:demo-long} shows a 65-byte input, one byte longer than $B$, and its SHA-256 digest used as a 32-byte input.
Both produce the same output.

\begin{figure}[!t]
\begin{Verbatim}[fontsize=\small,frame=single]
# "password", |P| = 8
$ openssl kdf -keylen 16 -kdfopt digest:SHA256 -kdfopt iter:1000 \
  -kdfopt hexsalt:000102030405060708090a0b0c0d0e0f \
  -kdfopt hexpass:70617373776f7264 PBKDF2
25:EB:86:AC:C7:6E:43:01:8F:18:B9:A8:F9:0C:2F:ED

# one zero byte appended, |P| = 9
$ openssl kdf -keylen 16 -kdfopt digest:SHA256 -kdfopt iter:1000 \
  -kdfopt hexsalt:000102030405060708090a0b0c0d0e0f \
  -kdfopt hexpass:70617373776f726400 PBKDF2
25:EB:86:AC:C7:6E:43:01:8F:18:B9:A8:F9:0C:2F:ED

# 56 zero bytes appended, |P| = 64 = B
$ openssl kdf -keylen 16 -kdfopt digest:SHA256 -kdfopt iter:1000 \
  -kdfopt hexsalt:000102030405060708090a0b0c0d0e0f \
  -kdfopt hexpass:70617373776f7264000000000000000000000000000000000000\
0000000000000000000000000000000000000000000000000000000000000000000000\
000000 PBKDF2
25:EB:86:AC:C7:6E:43:01:8F:18:B9:A8:F9:0C:2F:ED

# 57 zero bytes appended, |P| = 65 > B
$ openssl kdf -keylen 16 -kdfopt digest:SHA256 -kdfopt iter:1000 \
  -kdfopt hexsalt:000102030405060708090a0b0c0d0e0f \
  -kdfopt hexpass:70617373776f7264000000000000000000000000000000000000\
0000000000000000000000000000000000000000000000000000000000000000000000\
00000000 PBKDF2
10:09:0A:C5:B9:05:37:20:02:12:CF:2C:FE:E7:65:76
\end{Verbatim}
\caption{Zero-padding collisions in PBKDF2-SHA256 with OpenSSL.}
\label{fig:demo-zero}
\end{figure}

\begin{figure}[!t]
\begin{Verbatim}[fontsize=\small,frame=single]
# "a" x 65, |P| = 65 > B
$ openssl kdf -keylen 16 -kdfopt digest:SHA256 -kdfopt iter:1000 \
  -kdfopt hexsalt:000102030405060708090a0b0c0d0e0f \
  -kdfopt pass:aaaaaaaaaaaaaaaaaaaaaaaaaaaaaaaaaaaaaaaaaaaaaaaaaaaaaaa\
aaaaaaaaaa PBKDF2
E1:BD:D1:00:8F:02:40:EB:9B:59:32:E0:84:23:D6:83

# SHA-256 of the same password, used as the password
$ printf aaaaaaaaaaaaaaaaaaaaaaaaaaaaaaaaaaaaaaaaaaaaaaaaaaaaaaaaaaaaa\
aaaa | openssl dgst -sha256 -r
635361c48bb9eab14198e76ea8ab7f1a41685d6ad62aa9146d301d4f17eb0ae0 *stdin

$ openssl kdf -keylen 16 -kdfopt digest:SHA256 -kdfopt iter:1000 \
  -kdfopt hexsalt:000102030405060708090a0b0c0d0e0f \
  -kdfopt hexpass:635361c48bb9eab14198e76ea8ab7f1a41685d6ad62aa9146d30\
1d4f17eb0ae0 PBKDF2
E1:BD:D1:00:8F:02:40:EB:9B:59:32:E0:84:23:D6:83
\end{Verbatim}
\caption{Long-key collision in PBKDF2-SHA256 with OpenSSL.}
\label{fig:demo-long}
\end{figure}

\section{Collisions in scrypt} \label{sec:scrypt}

The scrypt function~\cite{RFC7914} is memory-hard.
It uses PBKDF2-HMAC-SHA256 only in its first and last steps, to process the input and to produce the output, and its memory-hard mixing runs between these two steps.
For the input $P$, salt $S$ and the scrypt parameters $N$, $r$ and $p$ (this $r$ is not related to $r$ in Algorithm~\ref*{alg:pbkdf2}), it computes the derived key $DK$ in three steps:
\begin{enumerate}[leftmargin=2em, itemsep=2pt, topsep=4pt, parsep=0pt]
  \item $M \gets \mathrm{PBKDF2}(P, S, 1, 128 \cdot r \cdot p)$,
  \item $M' \gets$ the memory-hard mixing (scryptROMix with the parameters $r$ and $N$) applied to each of the $p$ blocks of $M$,
  \item $DK \gets \mathrm{PBKDF2}(P, M', 1, \klen)$.
\end{enumerate}
The input $P$ is used only as the HMAC key in the two PBKDF2 calls.
The mixing in the second step processes only $M$ and does not use $P$.
By Proposition~\ref*{prop:pbkdf2}, two inputs with equal pre-processed keys produce the same $M$ in the first step, then the same $M'$, and finally the same $DK$.
The scrypt function therefore inherits all PBKDF2 collisions, with the SHA-256 block size $B = 64$, for any salt and any parameters $N$, $r$ and $p$.
A long-key collision in scrypt was already shown by Solar Designer in March 2014, in a tweet reproduced in his comment on~\cite{bynens-pbkdf2}.

\clearpage
Figure~\ref*{fig:demo-scrypt} repeats the examples of Section~\ref*{sec:demo} with the scrypt function in OpenSSL.
The inputs are taken from Figures~\ref*{fig:demo-zero} and~\ref*{fig:demo-long}, and they collide in the same way.
The digest in the last command is computed in Figure~\ref*{fig:demo-long}.

\begin{figure}[H]
\begin{Verbatim}[fontsize=\small,frame=single]
# "password", |P| = 8
$ openssl kdf -keylen 16 -kdfopt n:16384 -kdfopt r:8 -kdfopt p:1 \
  -kdfopt hexsalt:000102030405060708090a0b0c0d0e0f \
  -kdfopt hexpass:70617373776f7264 SCRYPT
EA:23:09:5E:98:1E:22:DB:97:49:2D:E2:6A:5E:5C:79

# 56 zero bytes appended, |P| = 64 = B
$ openssl kdf -keylen 16 -kdfopt n:16384 -kdfopt r:8 -kdfopt p:1 \
  -kdfopt hexsalt:000102030405060708090a0b0c0d0e0f \
  -kdfopt hexpass:70617373776f7264000000000000000000000000000000000000\
0000000000000000000000000000000000000000000000000000000000000000000000\
000000 SCRYPT
EA:23:09:5E:98:1E:22:DB:97:49:2D:E2:6A:5E:5C:79

# 57 zero bytes appended, |P| = 65 > B
$ openssl kdf -keylen 16 -kdfopt n:16384 -kdfopt r:8 -kdfopt p:1 \
  -kdfopt hexsalt:000102030405060708090a0b0c0d0e0f \
  -kdfopt hexpass:70617373776f7264000000000000000000000000000000000000\
0000000000000000000000000000000000000000000000000000000000000000000000\
00000000 SCRYPT
64:BF:B6:D2:E7:20:D0:6B:06:2A:8F:E8:4D:B0:89:91

# "a" x 65, |P| = 65 > B
$ openssl kdf -keylen 16 -kdfopt n:16384 -kdfopt r:8 -kdfopt p:1 \
  -kdfopt hexsalt:000102030405060708090a0b0c0d0e0f \
  -kdfopt pass:aaaaaaaaaaaaaaaaaaaaaaaaaaaaaaaaaaaaaaaaaaaaaaaaaaaaaaa\
aaaaaaaaaa SCRYPT
32:BA:9F:4B:58:BB:44:9B:2C:11:9F:7F:A4:39:88:D3

# SHA-256 of the same password, used as the password
$ openssl kdf -keylen 16 -kdfopt n:16384 -kdfopt r:8 -kdfopt p:1 \
  -kdfopt hexsalt:000102030405060708090a0b0c0d0e0f \
  -kdfopt hexpass:635361c48bb9eab14198e76ea8ab7f1a41685d6ad62aa9146d30\
1d4f17eb0ae0 SCRYPT
32:BA:9F:4B:58:BB:44:9B:2C:11:9F:7F:A4:39:88:D3
\end{Verbatim}
\caption{Zero-padding and long-key collisions in scrypt with OpenSSL.}
\label{fig:demo-scrypt}
\end{figure}

\section{Conclusion} \label{sec:conclusion}

PBKDF2 inherits both HMAC collision types.
Inputs that differ only in trailing zero bytes, up to the hash block size, produce the same output, and so do a long input and its hash, for any salt and iteration count.
The scrypt function inherits the same collisions, because it uses its input only as the PBKDF2 input.

Passwords typed by users contain no zero bytes and are usually shorter than the hash block size.
A zero-padding collision is then unreachable, and a long-key collision needs a password longer than the block size.
This is probably the reason why the property has received little attention.

The situation is different for binary input.
A uniformly random non-empty key of at most $B$ bytes ends with a zero byte with probability $1/256$.
Such a key collides with every key obtained by removing one or more of its trailing zero bytes.
Any protocol that uses PBKDF2 output to verify or identify a variable-length binary input inherits these collisions.
They affect PBKDF2 used as a verifier or fingerprint of its input, not the secrecy of derived keys.

An application can avoid the collisions in several ways:
\begin{itemize}[itemsep=2pt, topsep=4pt, parsep=0pt, partopsep=0pt]
  \item Accept only inputs of one fixed length, and validate the length outside the KDF. For a length of at most $B$ bytes, no two inputs collide. For a longer fixed length, colliding inputs require a collision of the hash function.
  \item Hash every input with a collision-resistant hash function to a fixed length of at most $B$ bytes before it is passed to PBKDF2.
  \item Prepend a fixed-size encoding of the input length, and reject inputs whose encoded form is longer than $B$ bytes. This limits the input to $B$ bytes minus the size of the length field.
  \item Use a KDF designed for binary keys, such as HKDF~\cite{RFC5869} with its extract step, where the input key is the HMAC message and not the HMAC key. The HKDF salt is used as the HMAC key, so the same collisions apply to a salt of variable length. HKDF has no work factor, so it is suitable only for high-entropy keys.
  \item If a slow function is needed for variable-length binary input, use Argon2~\cite{RFC9106}, which hashes the length of $P$ together with $P$. As shown in Section~\ref*{sec:scrypt}, scrypt does not remove the collisions.
\end{itemize}

PBKDF2 should not be used as a digest that verifies a binary key, unless the expected key length is known and checked independently.
The LUKS disk encryption format~\cite{luks1spec, luks2spec} uses PBKDF2 as such a digest for the volume key, and cryptsetup~2.8.7~\cite{cryptsetup287} made the key length check unconditional for this reason.
Before that, in some reencryption scenarios, a colliding key of a different length could pass the digest verification, which could lead to data corruption.
This real-world example shows that the collisions are not only of theoretical interest.

\setlength{\bibsep}{0pt plus 1pt}
\bibliographystyle{plainnat}
\bibliography{main}

@techreport{RFC2104,
  author      = {Hugo Krawczyk and Mihir Bellare and Ran Canetti},
  title       = {{HMAC: Keyed-Hashing for Message Authentication}},
  type        = {RFC},
  number      = {2104},
  institution = {IETF},
  year        = {1997},
  month       = feb,
  doi         = {10.17487/RFC2104},
  url         = {https://www.rfc-editor.org/rfc/rfc2104},
  note        = {Updated by RFC 6151}
}

@inproceedings{DodisRST12,
  author    = {Yevgeniy Dodis and Thomas Ristenpart and John P. Steinberger and Stefano Tessaro},
  title     = {{To Hash or Not to Hash Again? (In)differentiability Results for $H^2$ and HMAC}},
  booktitle = {Advances in Cryptology -- {CRYPTO} 2012},
  series    = {Lecture Notes in Computer Science},
  volume    = {7417},
  pages     = {348--366},
  publisher = {Springer},
  year      = {2012},
  doi       = {10.1007/978-3-642-32009-5_21},
  note      = {Full version: Cryptology ePrint Archive, Paper 2013/382, \url{https://eprint.iacr.org/2013/382}}
}

@techreport{fips198-1,
  author      = {{NIST}},
  title       = {{The Keyed-Hash Message Authentication Code (HMAC)}},
  type        = {FIPS Publication},
  number      = {198-1},
  institution = {U.S. Department of Commerce},
  year        = {2008},
  month       = jul,
  doi         = {10.6028/NIST.FIPS.198-1},
  url         = {https://nvlpubs.nist.gov/nistpubs/FIPS/NIST.FIPS.198-1.pdf}
}

@techreport{RFC8018,
  author      = {{Moriarty (Ed.)}, Kathleen and Burt Kaliski and Andreas Rusch},
  title       = {{PKCS \#5: Password-Based Cryptography Specification Version 2.1}},
  type        = {RFC},
  number      = {8018},
  institution = {IETF},
  year        = {2017},
  month       = jan,
  doi         = {10.17487/RFC8018},
  url         = {https://www.rfc-editor.org/rfc/rfc8018}
}

@techreport{NIST.SP.800-132,
  title       = {{Recommendation for Password-Based Key Derivation: Part 1: Storage Applications}},
  author      = {{S{\"o}nmez Turan}, Meltem and Elaine Barker and William Burr and Lily Chen},
  institution = {NIST},
  type        = {NIST Special Publication},
  number      = {800-132},
  year        = {2010},
  month       = dec,
  doi         = {10.6028/NIST.SP.800-132},
  url         = {https://csrc.nist.gov/pubs/sp/800/132/final}
}

@misc{cryptsetup287,
  author       = {{Cryptsetup project}},
  title        = {{Cryptsetup 2.8.7 Release Notes}},
  year         = {2026},
  month        = jul,
  howpublished = {\url{https://cdn.kernel.org/pub/linux/utils/cryptsetup/v2.8/v2.8.7-ReleaseNotes}}
}

@misc{luks1spec,
  author       = {Clemens Fruhwirth},
  title        = {{LUKS1 On-Disk Format Specification, Version 1.2.3}},
  year         = {2018},
  month        = jan,
  howpublished = {\url{https://cdn.kernel.org/pub/linux/utils/cryptsetup/LUKS_docs/on-disk-format.pdf}}
}

@misc{luks2spec,
  author       = {Milan Bro{\v z}},
  title        = {{LUKS2 On-Disk Format Specification, Version 1.1.5}},
  year         = {2026},
  month        = nov,
  howpublished = {\url{https://gitlab.com/cryptsetup/LUKS2-docs}}
}

@inproceedings{BellareCK96,
  author    = {Mihir Bellare and Ran Canetti and Hugo Krawczyk},
  title     = {{Keying Hash Functions for Message Authentication}},
  booktitle = {Advances in Cryptology -- {CRYPTO} '96},
  series    = {Lecture Notes in Computer Science},
  volume    = {1109},
  pages     = {1--15},
  publisher = {Springer},
  year      = {1996},
  doi       = {10.1007/3-540-68697-5_1}
}

@inproceedings{Bellare06,
  author    = {Mihir Bellare},
  title     = {{New Proofs for NMAC and HMAC: Security Without Collision-Resistance}},
  booktitle = {Advances in Cryptology -- {CRYPTO} 2006},
  series    = {Lecture Notes in Computer Science},
  volume    = {4117},
  pages     = {602--619},
  publisher = {Springer},
  year      = {2006},
  doi       = {10.1007/11818175_36}
}

@techreport{fips202,
  author      = {{NIST}},
  title       = {{SHA-3 Standard: Permutation-Based Hash and Extendable-Output Functions}},
  type        = {FIPS Publication},
  number      = {202},
  institution = {U.S. Department of Commerce},
  year        = {2015},
  month       = aug,
  doi         = {10.6028/NIST.FIPS.202},
  url         = {https://nvlpubs.nist.gov/nistpubs/FIPS/NIST.FIPS.202.pdf}
}

@techreport{RFC9106,
  author      = {Alex Biryukov and Daniel Dinu and Dmitry Khovratovich and Simon Josefsson},
  title       = {{Argon2 Memory-Hard Function for Password Hashing and Proof-of-Work Applications}},
  type        = {RFC},
  number      = {9106},
  institution = {IRTF},
  year        = {2021},
  month       = sep,
  doi         = {10.17487/RFC9106},
  url         = {https://www.rfc-editor.org/rfc/rfc9106}
}

@misc{openssl-kdf,
  author       = {{OpenSSL Project}},
  title        = {{openssl-kdf(1): perform Key Derivation Function operations}},
  year         = {2026},
  howpublished = {\url{https://docs.openssl.org/master/man1/openssl-kdf/}},
  note         = {Accessed December 2026}
}

@misc{bynens-pbkdf2,
  author       = {Mathias Bynens},
  title        = {{PBKDF2+HMAC hash collisions explained}},
  year         = {2014},
  month        = mar,
  howpublished = {\url{https://mathiasbynens.be/notes/pbkdf2-hmac}}
}

@techreport{RFC5869,
  author      = {Hugo Krawczyk and Pasi Eronen},
  title       = {{HMAC-based Extract-and-Expand Key Derivation Function (HKDF)}},
  type        = {RFC},
  number      = {5869},
  institution = {IETF},
  year        = {2010},
  month       = may,
  doi         = {10.17487/RFC5869},
  url         = {https://www.rfc-editor.org/rfc/rfc5869}
}

@techreport{RFC7914,
  author      = {Colin Percival and Simon Josefsson},
  title       = {{The scrypt Password-Based Key Derivation Function}},
  type        = {RFC},
  number      = {7914},
  institution = {IETF},
  year        = {2016},
  month       = aug,
  doi         = {10.17487/RFC7914},
  url         = {https://www.rfc-editor.org/rfc/rfc7914}
}

@inproceedings{StevensBKAM17,
  author    = {Marc Stevens and Elie Bursztein and Pierre Karpman and Ange Albertini and Yarik Markov},
  title     = {{The First Collision for Full SHA-1}},
  booktitle = {Advances in Cryptology -- {CRYPTO} 2017},
  series    = {Lecture Notes in Computer Science},
  volume    = {10401},
  pages     = {570--596},
  publisher = {Springer},
  year      = {2017},
  doi       = {10.1007/978-3-319-63688-7_19}
}

@misc{php-bug-71918,
  author       = {{PHP Bug Tracking System}},
  title        = {{Doc Bug \#71918: hash\_pbkdf2() strips trailing \textbackslash 0 in \$password}},
  year         = {2016},
  month        = mar,
  howpublished = {\url{https://bugs.php.net/bug.php?id=71918}}
}

\end{document}